\documentclass[12pt]{article}
\usepackage{hyperref}
\usepackage{amsfonts}
\usepackage{enumerate}
\usepackage{enumitem}
\usepackage{graphicx}

\usepackage{gensymb}
\usepackage{amsmath}
\usepackage{mathtools}
\usepackage{setspace}
\usepackage{color}
\usepackage{array}
\usepackage[font={small}]{caption}
\usepackage{eurosym}
\usepackage{amsmath}
\usepackage{amsfonts}
\usepackage{amssymb}
\usepackage{pifont}% http://ctan.org/pkg/pifont
\usepackage{graphics}
\usepackage{array}
\usepackage{shortvrb}
\usepackage{epsf}
\usepackage{graphicx}
\usepackage{caption}
\usepackage{rotating}
\usepackage{wasysym}
\usepackage{multirow}
\usepackage{empheq}
\usepackage{acronym}
\usepackage{epstopdf}
\usepackage{flushend}
\usepackage{caption}
\usepackage{comment}
\usepackage{float}
\usepackage{subcaption}
\usepackage{multirow,array}
\usepackage{lineno}
\usepackage{upgreek}
\usepackage{amsmath}
\usepackage{amsthm}
\usepackage{tikz}
\usepackage{graphicx}
\usepackage{amsthm}

\graphicspath{{./figs/}}
\DeclareGraphicsExtensions{.pdf}

\begin{document}
\begin{center}
{\large\bf {Mathematical Modeling of the Evolution of the Internal Structure of Materials}}

\vskip.20in

Ioannis Dassios$^{1*}$

\vspace{2mm}
\footnotesize
$^1$Aristotle University of Thessaloniki, Greece

\vspace{2mm}
$^*$An Undergraduate Problem in Partial Differential Equations
\end{center}

{\footnotesize
\noindent
\textbf{Abstract.} In civil engineering, understanding
the internal structure of construction materials is
important for assessing their strength, durability,
and mechanical behaviour. Materials such as steel
consist of many small crystalline regions, known as
grains. The interfaces separating these regions are
called grain boundaries and form interconnected
networks within the material. These boundaries can
move and change their geometry, affecting the internal
structure of the material over time.
An interesting research question is which material
properties and geometric characteristics determine
whether these networks, whose evolution is described
by a system of partial differential equations, remain
stable or undergo significant changes. The main
challenge is to establish mathematical conditions
under which these networks are stable or unstable. The findings may contribute to a better understanding
of the behaviour of construction materials and support
the development of materials with improved mechanical
properties.
\\[3pt]
\\[3pt]
\vskip.2in

\section{Introduction}

Many engineering materials, including metals and ceramics, have a polycrystalline structure consisting of numerous crystalline regions, commonly referred to as grains.
The interfaces separating neighboring grains are known as grain boundaries. These interfaces play an important role in the evolution of the material microstructure, since they can move, change their geometry, and interact with one another. Grain boundaries may intersect at
junctions, forming interconnected systems whose interfaces
evolve collectively. Such systems can be viewed as
dynamical networks of evolving curves. Examples of
grain-boundary networks in engineering materials are
illustrated in Fig.~\ref{fig:grains}, \cite{RWTH,InoxDadi,Waelzholz}. An example of the
evolution of such a network over time is illustrated
in Fig.~\ref{fig:evolution}, \cite{Das1}. In many cases, these dynamical networks form
hexagonal or approximately hexagonal patterns.
The hexagon is the regular polygon with the largest
number of sides that can tessellate the plane
without gaps or overlaps. This geometric property
makes hexagonal arrangements particularly
interesting in science and engineering, as they
allow an efficient and uniform distribution of
neighboring cells. Examples of such networks in
nature include polycrystalline camphor--ethanol
mixtures, soap bubbles, and honeycombs, as
illustrated in Fig.~\ref{fig:hexagonal}, \cite{Das2}.

\begin{figure}[htbp]
\centering
\includegraphics[width=0.32\textwidth,height=3.5cm,
keepaspectratio]{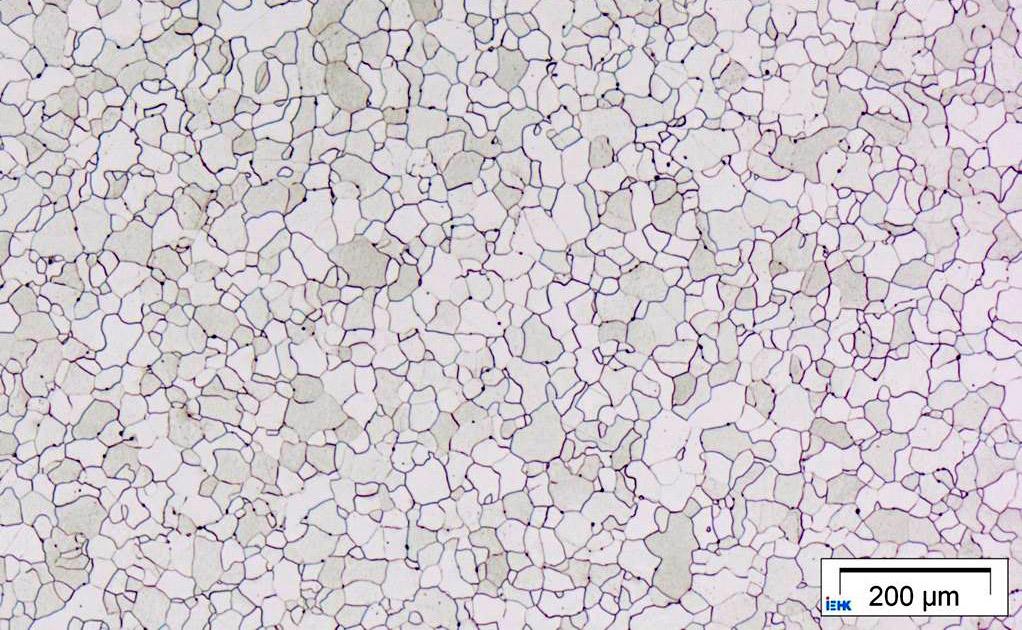}
\hfill
\includegraphics[width=0.32\textwidth,height=3.5cm,
keepaspectratio]{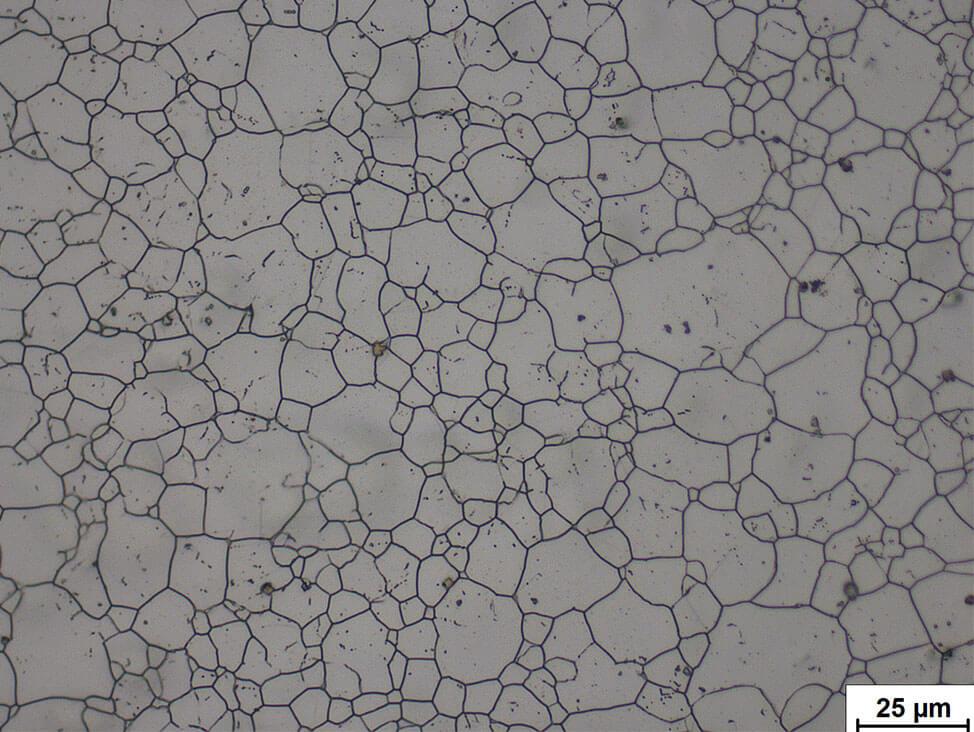}
\hfill
\includegraphics[width=0.32\textwidth,height=3.5cm,
keepaspectratio]{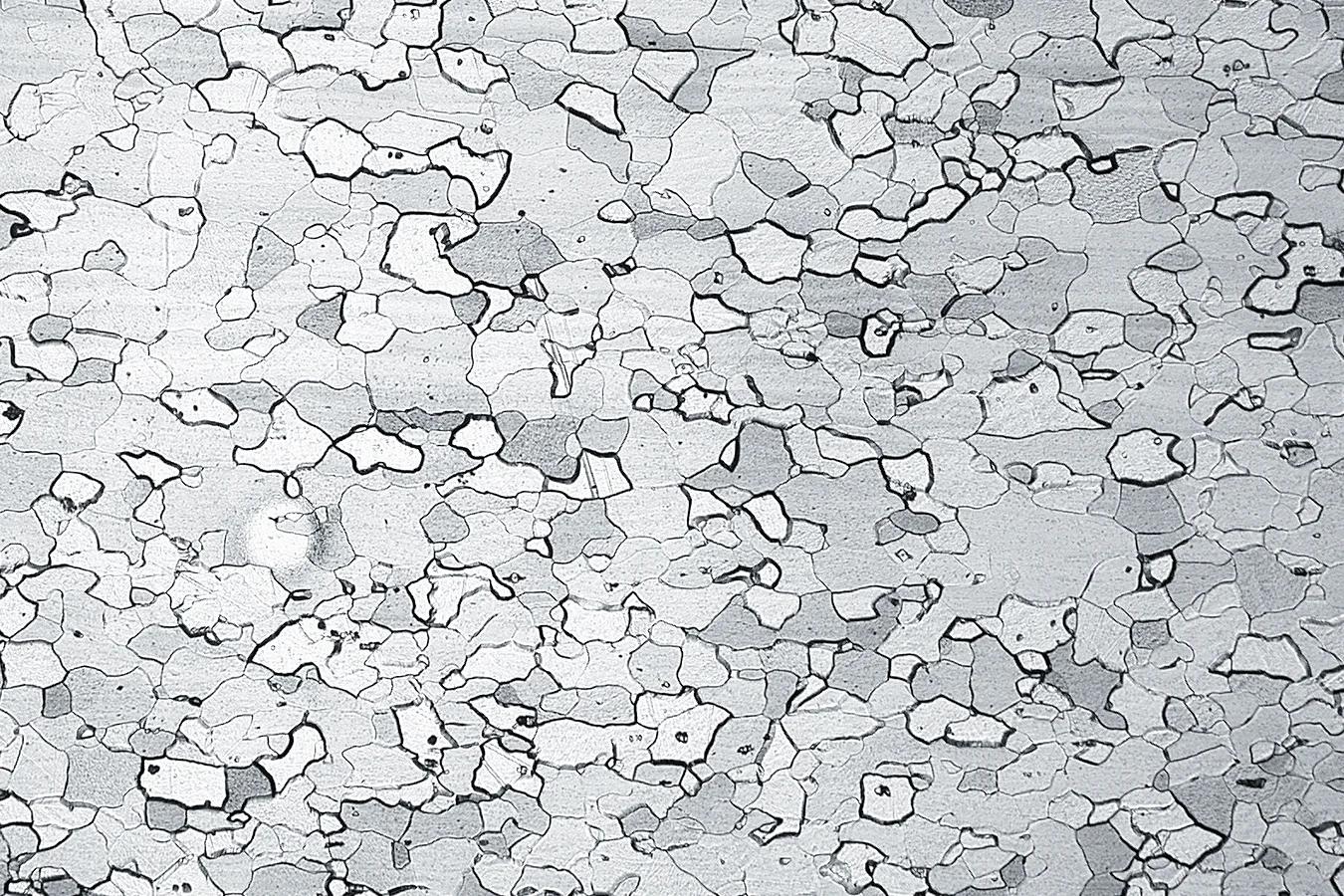}
\caption{Microstructures of different types of steel,
illustrating grains, grain boundaries, and triple
junctions forming interconnected networks.
Sources (from left to right): RWTH Aachen University,
InoxDadi, and Waelzholz.}
\label{fig:grains}
\end{figure}

\begin{figure}[htbp]
\centering
\includegraphics[width=0.9\textwidth]{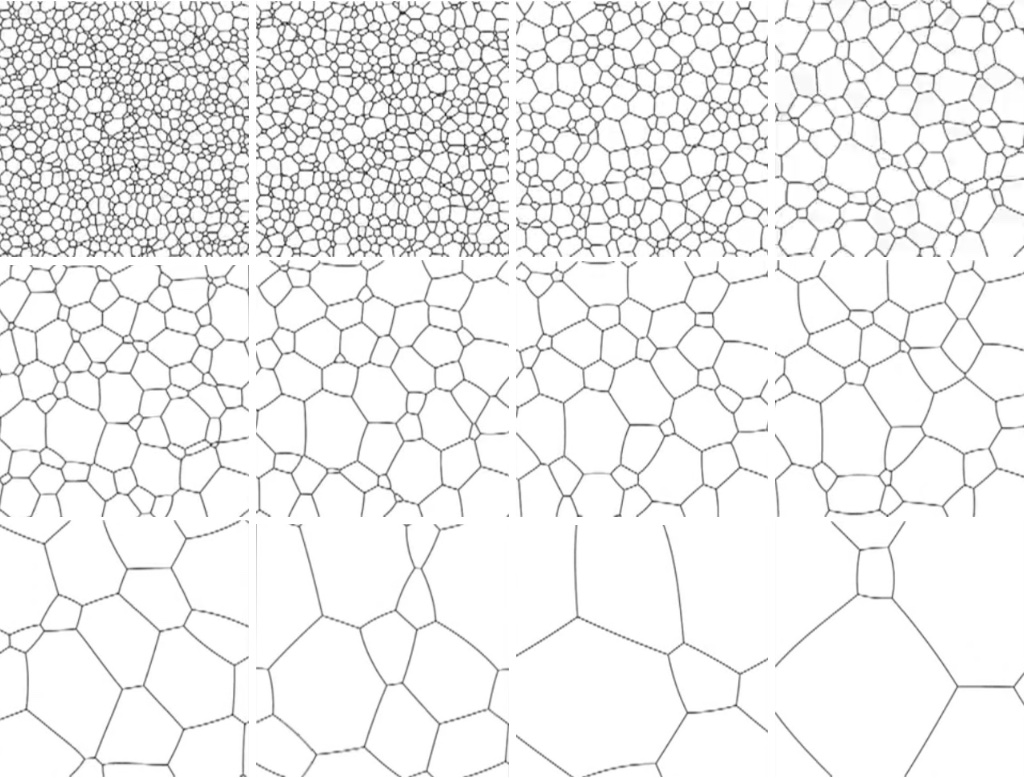}
\caption{Evolution of a network in 57 s.}
\label{fig:evolution}
\end{figure}

\begin{figure}[h!]
\centering
\includegraphics[width=1\textwidth]{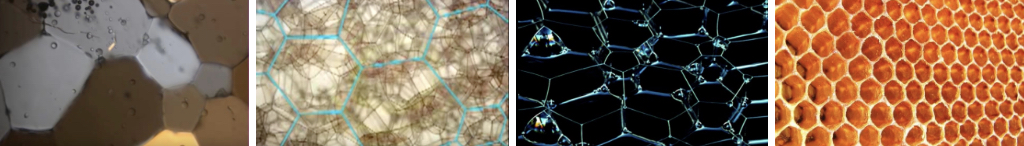}
\caption{Polycrystalline camphor-ethanol mixture, soap bubbles and honeycomb.}
\label{fig:hexagonal}
\end{figure}

Dynamical networks have attracted considerable interest
due to their mathematical complexity \cite{Das1,Das2,Das3,Das4} and applications in
differential geometry, \cite{Freire,Lenes,Pozzi}, as well as in
materials science \cite{Das5,Das6,Das7,Ruzz}and engineering, see \cite{Das8,Das9,Das10,Das11,Das12}.
The mathematical study of these networks involves the
formulation of nonlinear partial differential equations
(PDEs), the development of numerical methods for their
approximation, see \cite{Elliot,Li,Wang},
and the study of existence and stability of stationary
configurations, see \cite{Das1,Das2,Das3,Das4}. Specific investigations have
addressed the nonlinear stability of networks with triple
junctions and perpendicular boundary contact, see
\cite{Garcke2009}, the stability of anisotropic
curvature-driven networks, see \cite{Gosswein2024},
and the long-time behavior of grain-boundary networks
involving lattice misorientations, see \cite{Kagaya2024}. Beyond its mathematical interest, the study of
grain-boundary evolution is also relevant to civil
engineering, since the microstructure of construction
materials can influence their mechanical properties
and long-term performance. For example, grain size
and grain-boundary arrangements in structural steels
and welded components are important aspects of
material characterization, see \cite{Fustar2018}. From this perspective, mathematical
models of grain-boundary motion and stability can
contribute to the development of more detailed
microstructure-based descriptions of engineering
materials and support the development of improved
construction materials.

The proposed research builds upon previous work
\cite{Das3,Das4} on dynamical networks, extending
their study to applications in materials science
and civil engineering. We consider a network of
three grain boundaries meeting at a common junction
within a bounded domain. The proposed research builds upon previous work
\cite{Das3,Das4} on dynamical networks, extending
their study to applications in materials science
and civil engineering. We consider a network of
three grain boundaries meeting at a common junction
within a bounded domain. Each grain boundary is
characterized by two material parameters: its interfacial
energy, which represents the energy per unit area
associated with the boundary, and its mobility,
which describes how easily the boundary can move
within the material. The motion of the grain boundaries
is described by a system of partial differential
equations, subject to appropriate conditions at
the common junction and the external boundary
of the domain. The motion of the grain boundaries
is described by a system of partial differential
equations, subject to appropriate conditions at
the common junction and the external boundary
of the domain. The main research objective is to investigate
how material properties, such as interfacial
energies and mobilities, and geometric
characteristics, such as the lengths of the
grain boundaries, the angles between them, and
the shape of the external boundary, influence
the stability of the network. Of particular interest is the identification of
conditions under which the network remains close
to its original configuration following a small
perturbation, returns to it, or moves away from it.

\section{Mathematical Modeling of Grain-Boundary Dynamics}

We consider a dynamical network consisting of three
evolving grain boundaries that meet at a common triple
junction within a bounded domain
$\Omega\subset\mathbb{R}^2$.
The other endpoint of each grain boundary lies on
the external boundary $\partial\Omega$. Let $u_i(x,t)=(u_{i1}(x,t),u_{i2}(x,t))$,
$i=1,2,3$, denote the parametric representation
of each grain boundary, where $x\in[0,1]$ is the
spatial parameter and $t$ is time.
For each curve, $x=0$ corresponds to the common
triple junction and $x=1$ to its endpoint on
$\partial\Omega$. Throughout this section, subscripts $t$ and $x$
denote partial derivatives with respect to time
and the spatial parameter, respectively. Each grain boundary is characterized by its
interfacial energy $\gamma_i>0$ and mobility $M_i>0$.

We assume that each grain boundary is represented
by a sufficiently smooth regular curve, i.e.,
$|u_{ix}|\neq 0$.
Let $T_i$, $N_i$, and $k_i$ denote its unit tangent
vector, unit normal vector, and curvature, respectively. Assuming that the evolution of each grain boundary
is governed by its curvature, we have
\[
u_{it}\cdot N_i=M_i\gamma_i k_i,
\quad i=1,2,3.
\]
From differential geometry, we have
\[
k_iN_i=\frac{1}{|u_{ix}|^2}
\left(u_{ixx}-(u_{ixx}\cdot T_i)T_i\right),
\]
where
\[
T_i=\frac{u_{ix}}{|u_{ix}|}.
\]
By prescribing the tangential velocity as
\[
u_{it}\cdot T_i=
\frac{M_i\gamma_i}{|u_{ix}|^2}
(u_{ixx}\cdot T_i),
\]
we obtain the following nonlinear system of PDEs:
\begin{equation}\label{eq1}
u_{it}=\frac{M_i\gamma_i}{|u_{ix}|^2}u_{ixx},
\quad i=1,2,3.
\end{equation}
This realtion describes the evolution of the grain
boundaries, taking into account their geometry,
interfacial energies, and mobilities.
The system \eqref{eq1} must be supplemented by
appropriate conditions at the triple junction
($x=0$) and at the external boundary ($x=1$).
The formulation of these conditions is part
of the proposed research.

Of particular interest is the linearization of
\eqref{eq1} around a stationary configuration
consisting of three straight grain boundaries
of lengths $L_i$, $i=1,2,3$. Each stationary grain boundary is parametrized
with constant speed, so that $|u_{ix}|=L_i$
at the stationary configuration. The linearized system is given by
\begin{equation}\label{eq2}
v_{it}=\frac{M_i\gamma_i}{L_i^2}v_{ixx},
\quad i=1,2,3,
\end{equation}
where $v_i(x,t)\in\mathbb{R}^2$ denotes the
perturbation of grain boundary $i$.

The main objective of the proposed research is
to study the stability of the linearized system
\eqref{eq2}. More specifically, the following
research tasks are proposed:

\begin{enumerate}

\item Consider a network of three grain boundaries
meeting at a common triple junction within a
bounded domain and formulate appropriate conditions:
\begin{itemize}
\item Intersection conditions at the triple junction.
\item Angle conditions at the triple junction,
taking into account the interfacial energies.
\item Intersection conditions at the external
boundary of the domain.
\item Contact angle conditions between the grain
boundaries and the external boundary.
\end{itemize}

\item Linearize the above conditions around the stationary
configuration and solve the system of PDEs
\eqref{eq2} subject to these linearized conditions. Determine the eigenvalues
and the corresponding eigenfunctions of the system
and investigate under which conditions the stationary
configuration is stable or unstable.

\item Investigate how the stability of the network
depends on the interfacial energies $\gamma_i$,
the mobilities $M_i$, the grain-boundary lengths
$L_i$, the angles at the triple junction, and the
geometry of the external boundary.

\item Develop numerical simulations to illustrate
the evolution of stable and unstable grain-boundary
networks under different material and geometric
parameters.

\end{enumerate}

From a civil engineering perspective, the stability
analysis of grain-boundary networks is important
for understanding how the microstructure of
construction materials responds to small
perturbations. Since grain size and grain-boundary
arrangements influence mechanical properties such
as strength, ductility, and fracture resistance,
identifying the material and geometric parameters
that promote microstructural stability may
contribute to material characterization and the
development of construction materials with improved
mechanical properties and long-term performance.


\begin{thebibliography}{}

\bibitem{RWTH} RWTH Aachen University (n.d.).
Ferrite microstructure. \emph{Metallography Image Database}.

\bibitem{InoxDadi} InoxDadi (n.d.).
Ferritic stainless steels. \emph{Materials Database}.

\bibitem{Waelzholz} Waelzholz (n.d.).
Ferritic chromium stainless steel.
\emph{Precision Stainless Steel Strip}.


\bibitem{Das1} Dassios I. (2015). Stability of basic steady states of networks in bounded domains. \emph{Computers \& Mathematics with Applications}, Elsevier, Volume 70, Issue 9, pp. 2177--2196.

\bibitem{Das2} Dassios, I. K. (2018). Stability of bounded
dynamical networks with symmetry. \emph{Symmetry}.
10(4): 121.

\bibitem{Das3} Boutarfa, B. and Dassios, I. K. (2017).
A stability result for a network of two triple junctions
on the plane. \emph{Mathematical Methods in the Applied
Sciences}. 40(17): 6076--6084.



\bibitem{Das4} Dassios I., Tzounas G., Milano F., \textit{A bounded dynamical network of curves and the stability of its steady states.} Mathematical Methods in the Applied Sciences, Wiley, Volume 48, Issue 7, Pages 7906--7917 (2025).

\bibitem{Freire} Freire, A. (2010). Mean Curvature Motion of Triple Junctions of Graphs in Two Dimensions. \emph{Communications in Partial Differential Equations}. 35(2): 302-327.

\bibitem{Lenes} Lenes, E., Mallea-Zepeda, E., Robbiano, M., \& Rodríguez, J. (2018). On the diameter and incidence energy of iterated total graphs. Symmetry, 10(7), 252.

\bibitem{Pozzi} Pozzi, Paola, and Björn Stinner. \emph{On motion by curvature of a network with a triple junction.} The SMAI journal of computational mathematics 7 (2021): 27-55.


\bibitem{Das5} Dassios I., Jivkov A., Abu--Muharib A., James P., \textit{A mathematical model for plasticity and damage: A discrete calculus formulation.} Journal of Computational and Applied Mathematics, Elsevier, Volume 312, Pages 27--38 (2017).

\bibitem{Das6} Dassios, I., O'Keeffe, G. and Jivkov, A. P. (2018).
A mathematical model for elasticity using calculus on discrete
manifolds. \emph{Mathematical Methods in the Applied Sciences}.
41(18): 9057--9070.


\bibitem{Das7} Dassios, I., Tzounas, G., Milano, F. and
Jivkov, A. (2024). A discrete model for force-based
elasticity and plasticity. \emph{Journal of Computational
and Applied Mathematics}. 444: 115796.

\bibitem{Ruzz} Ruzzenenti, F.; Garlaschelli, D.; Basosi, R. Complex Networks and Symmetry II: Reciprocity and Evolution of World Trade. Symmetry 2010, 2, 1710-1744. doi: 10.3390/sym2031710


\bibitem{Das8} O'Keeffe, G. J. and Dassios, I. K. (2019).
Ideas from bounded confidence theory applied to dynamical
networks of interacting free-bodies. \emph{Frontiers in Physics}.
7: 131.


\bibitem{Das9} Ekhtiari, A., Dassios, I., Liu, M.
and Syron, E. (2019). A novel approach to model a gas
network. \emph{Applied Sciences}. 9(6): 1047.

\bibitem{Das10} Dassios, I. and Font, F. (2021).
Solution method for the time-fractional hyperbolic heat
equation. \emph{Mathematical Methods in the Applied Sciences}.
44(15): 11844--11855.

\bibitem{Das11} Dassios, I. and Syron, E. (2026).
A numerical method for a reformulated nonlinear gas
transmission model. \emph{International Journal of Applied
and Computational Mathematics}. 12(4): 51.

\bibitem{Das12} Dassios, I. and Syron, E. (2026).
Dynamic modeling and analysis of coupled hydrogen--gas--electricity
networks. \emph{Journal of Computational and Applied Mathematics}.
482: 117333.

\bibitem{Elliot} M Elliott, Charles, and Hans Fritz. \emph{On approximations of the curve shortening flow and of the mean curvature flow based on the DeTurck trick.} IMA Journal of Numerical Analysis 37.2 (2017): 543-603.


\bibitem{Li} Li, H. B., Song, M. Y., Zhong, E. J., \& Gu, X. M. (2019). Numerical gradient schemes for heat equations based on the collocation polynomial and Hermite interpolation. Mathematics, 7(1), 93.



\bibitem{Wang} Wang, X.; Jiang, G.-P.; Wu, X. State. Estimation for General Complex Dynamical Networks with Incompletely Measured Information. Entropy 2018, 20, 5. doi: 10.3390/e20010005

\bibitem{Garcke2009}
Garcke, H., Kohsaka, Y. and \v{S}ev\v{c}ovi\v{c}, D. (2009).
Nonlinear stability of stationary solutions for curvature flow with triple junction.
\emph{Hokkaido Mathematical Journal}, 38(4): 721--769.



\bibitem{Gosswein2024}
G\"o\ss wein, M., Novaga, M. and Pozzi, P. (2024).
Stability analysis for the anisotropic curve shortening flow of planar networks.
\emph{Partial Differential Equations and Applications}, 5(5): Article 28.






\bibitem{Kagaya2024}
Kagaya, T., Mizuno, M. and Takasao, K. (2024).
Long time behavior for a curvature flow of networks related to grain boundary motion with the effect of lattice misorientations.
\emph{Annali della Scuola Normale Superiore di Pisa, Classe di Scienze}, 25: 2369--2450.

\bibitem{Fustar2018}
Fuštar, B., Lukačević, I. and Dujmović, D. (2018).
Review of Fatigue Assessment Methods for Welded
Steel Structures.
Advances in Civil Engineering, 2018,
Article ID 3597356.









\end{thebibliography}
\end{document}